\documentclass[conference]{IEEEtran}
\IEEEoverridecommandlockouts

\usepackage[T1]{fontenc}
\usepackage[utf8]{inputenc}
\usepackage[scaled=0.85]{sourcecodepro}
\usepackage{cite}
\usepackage{url}
\usepackage{amsmath,amssymb,amsfonts}
\usepackage{graphicx}
\usepackage{textcomp}
\usepackage{xcolor}
\usepackage{booktabs}
\usepackage{array}
\usepackage{tabularx}
\usepackage{caption}
\usepackage{subcaption}
\usepackage{upquote}
\usepackage{listings}
\usepackage{fvextra}
\usepackage{etoolbox}
\usepackage{tikz}
\usetikzlibrary{arrows.meta}
\usepackage{float}
\newcolumntype{R}{>{\raggedleft\arraybackslash}X}

\newcommand{\stitle}[1]{\par\smallskip\noindent\textbf{#1}\ }

\newcommand{\myNum}[1]{(\emph{#1})}

\usepackage[skins]{tcolorbox}
\newtcolorbox{issuebox}[1]{
  colback=gray!4, colframe=gray!60!black, coltitle=white,
  fonttitle=\bfseries\footnotesize, fontupper=\footnotesize,
  title={#1}, boxrule=0.5pt, arc=1.5pt,
  left=4pt, right=4pt, top=3pt, bottom=3pt, boxsep=2pt,
before skip=5pt, after skip=5pt}

\newtcolorbox{findingbox}{
  enhanced, colback=black!7, colframe=black!7, sharp corners,
  borderline west={2.5pt}{0pt}{black!55},
  fontupper=\small, boxrule=0pt, arc=0pt,
  left=6pt, right=6pt, top=4pt, bottom=4pt,
before skip=6pt, after skip=6pt}

\newcommand{\plain}[1]{\mbox{\footnotesize\ttfamily\detokenize{#1}}}
\definecolor{pydecorator}{rgb}{0.36,0.21,0.80}
\lstdefinestyle{pythonname}{
  basicstyle=\footnotesize\ttfamily, columns=fullflexible, keepspaces=true,
  morekeywords={else},
  keywordstyle=\bfseries\color[rgb]{0.13,0.29,0.53},
  moredelim=[l][\bfseries\color{pydecorator}]{@},
  literate={.}{{\textcolor[rgb]{0.81,0.36,0.00}{\textbf{.}}}}1
           {(}{{\textbf{(}}}1 {)}{{\textbf{)}}}1
}
\newcommand{\py}{\lstinline[style=pythonname]}

\ExplSyntaxOn
\newcommand{\FormatDiffLine}[1]{%
  \group_begin:
  \tl_if_head_eq_charcode:nNT {#1} + {\color[rgb]{0.00,0.63,0.00}}
  \tl_if_head_eq_charcode:nNT {#1} - {\color[rgb]{0.64,0.00,0.00}}
  #1
  \group_end:
}
\ExplSyntaxOff
\DefineVerbatimEnvironment{codediff}{Verbatim}{
  fontsize=\scriptsize, breaklines=true,
  formatcom=}
\BeforeBeginEnvironment{codediff}{\vspace{-2pt}}
\AfterEndEnvironment{codediff}{\vspace{-7pt}}

\begin{document}

\title{An Anatomy of Agent-Specific Bugs in LLM-Based Multi-Agent Systems}

\author{
  \IEEEauthorblockN{Daniel Liu\IEEEauthorrefmark{1}}
  \IEEEauthorblockA{\textit{Louisiana State University}\\dliu26@lsu.edu}
  \and
  \IEEEauthorblockN{Krishna Upadhyay\IEEEauthorrefmark{1}}
  \IEEEauthorblockA{\textit{Louisiana State University}\\kupadh4@lsu.edu}
  \and
  \IEEEauthorblockN{A.B. Siddique}
  \IEEEauthorblockA{\textit{University of Kentucky}\\siddique@cs.uky.edu}
  \and
  \IEEEauthorblockN{Umar Farooq}
  \IEEEauthorblockA{\textit{Louisiana State University}\\ufarooq@lsu.edu}
  \thanks{\IEEEauthorrefmark{1}Equal contributions.}
}

\maketitle

\begin{abstract}
  Multi-agent systems~(MAS) built on large language models~(LLMs)
  are increasingly implemented with agentic frameworks.
  Their failures are hard to localize, and many raise no error at all.
  Prior studies classify agent framework bugs by root cause and
  symptom, but none uses the fix to locate where a bug originates in
  the agent's execution or tests how that origin relates to how the
  bug manifests.
  We study 303 fixed agent-specific bugs from six widely used agentic
  frameworks, each paired with its merged repair, and label each bug
  along three dimensions: root cause, lifecycle origin, and
  manifestation.
  Control- and data-logic faults in the orchestration code form the
  largest group of root causes.
  A second class is specific to multi-agent coordination: faulty
  handoffs and lost shared context.
  Most defects arise as the agent turns its plan into tool calls and
  executes the workflow.
  Where a defect originates is associated with how it manifests:
  defects at the model--tool boundary raise explicit errors, whereas
  defects in the agent's output pipeline fail silently.
  Silent failure is the most common manifestation, which makes
  detection a key reliability challenge.
  We release the labeled dataset.

\end{abstract}


\section{Introduction}

Multi-agent systems (MAS) coordinate autonomous large language
model~(LLM) agents that collaborate, delegate, and invoke external
tools to carry out complex tasks such as multi-step research and
workflow automation.
Frameworks such as AutoGen~\cite{autogen} and Semantic
Kernel~\cite{semantickernel} implement the orchestration layer
beneath these systems: agent definitions, inter-agent
communication, and the control and data flow between agents.
Every application built on a framework inherits its
defects~\cite{b1, jetbrains2026}, and because the fault lies in
framework code, application developers struggle to locate it.
Where in an agent's execution these defects originate, and how that
origin relates to the way they manifest, remains open.

\begin{table*}[t!]
  \caption{Representative agent-specific bugs from the six studied MAS frameworks, each labeled with its root cause, manifestation, and lifecycle origin.}
  \vspace{-0.5em}
  \label{tab:examples}
  \centering
  \setlength{\tabcolsep}{4pt}
  \begin{tabular}{p{2.0cm}p{0.86cm}p{7.44cm}p{2.0cm}p{2.0cm}p{2.0cm}}
    \toprule
    \textbf{Framework} & \textbf{ID} & \textbf{Description} & \textbf{Root cause} & \textbf{Lifecycle stage} & \textbf{Manifestation} \\
    \midrule
    AutoGen~\cite{autogenrepo} & \#5736 & When a tool parameter is annotated with a Pydantic model, the incoming JSON is not converted to that type, and the function silently receives a raw dict. & Tool schema & Tool invocation & Tool call error \\
    Mastra~\cite{mastra} & \#7319 & \texttt{reasoning-delta} chunks are not emitted in the stream output, because the caller's provider options never reach the model call. & Agent handoff & Execution & Silent failure \\
    Semantic Kernel~\cite{semantickernel} & \#11999 & An agent with a message callback causes messages to be returned out of order. & Execution order & Execution & Incorrect output \\
    Gemini CLI~\cite{geminicli} & \#13113 & A directory of large PDFs is processed in one operation; a faulty token estimate trips context-window limits and ends the run early. & Data transformation & Execution & Premature termination \\
    Dify~\cite{dify} & \#5496 & An error is raised on the second question after the first function call when using a specific model. & Branch logic & Tool invocation & Unhandled error \\
    Agent Framework~\cite{agentframework} & \#5173 & During clone-for-handoff, the executor copies agent-level middleware instead of all middleware, so function-level middleware is dropped and never executes. & Agent handoff & Multi-agent coordination & Silent failure \\
    \bottomrule
  \end{tabular}
  \vspace{-1.5em}
\end{table*}

Most MAS research focuses on capabilities, such as architectures,
coordination protocols, and benchmark accuracy~\cite{guo,xi,agentbench}.
Xue et al.~\cite{xue2025} classified fixed bugs in three LLM agent
frameworks by root cause, symptom, and architectural component,
finding code-logic faults and API misuse the dominant root causes.
Zhang et al.~\cite{zhang2026agentic} extended this to five agentic
frameworks and the conditions that trigger each bug.
Both locate a bug in an architectural component of the code, so
neither connects where in the agent's execution a bug originates to
how it manifests.
Zhu et al.~\cite{zhu2026bugs} map bugs in two frameworks to lifecycle
stages, but from issue reports alone, so a stage records where the
report places a bug, not where the fix shows it originated.
Agent-specific defects need that connection.
Their root causes lie in how a framework orchestrates agents, invokes
tools, and coordinates handoffs, so each defect originates at a stage
of execution. Whether that origin is associated with manifestation is
not obvious, because many defects stay silent and surface downstream,
in a later lifecycle stage.
Connecting manifestation to origin tells developers where to look.

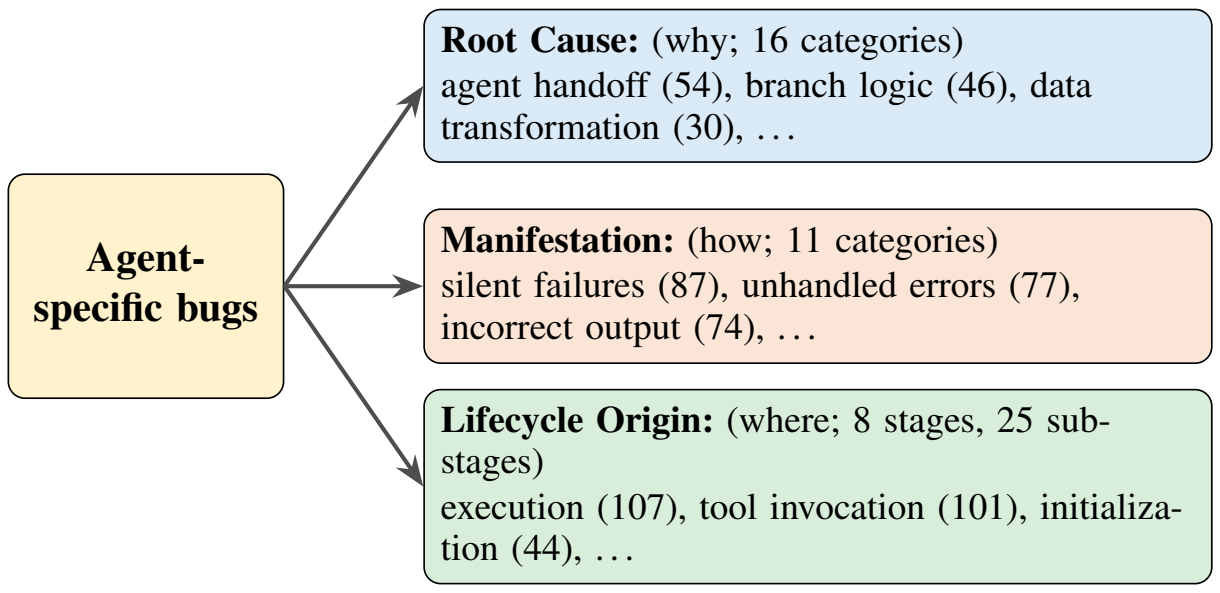
\begin{figure}[t]
  \centering
  \definecolor{figblue}{RGB}{219,234,247}%
  \definecolor{figgreen}{RGB}{216,238,219}%
  \definecolor{figpeach}{RGB}{251,229,214}%
  \definecolor{figcream}{RGB}{255,242,204}%
  \resizebox{0.9\columnwidth}{!}{%
    \begin{tikzpicture}[
        root/.style={draw, rounded corners, fill=figcream,
        align=center, minimum height=1.9cm, text width=2.1cm, font=\bfseries},
        dim/.style={draw, rounded corners, align=left, text
        width=6.4cm, inner sep=4pt, font=\small},
        rcd/.style={dim, fill=figblue}, mfd/.style={dim,
        fill=figpeach}, std/.style={dim, fill=figgreen},
      ar/.style={-{Stealth}, gray!60!black, line width=1pt}]
      \node[root] (b) at (0,0) {Agent-specific bugs};
      \node[rcd] (rc) at (5.7,1.7)  {\textbf{Root Cause:} (why; 16
        categories)\\[1pt] agent handoff (54), branch logic (46), data
      transformation (30), \dots};
      \node[mfd] (mf) at (5.7,0)    {\textbf{Manifestation:} (how; 11
        categories)\\[1pt] silent failures (87), unhandled errors (77),
      incorrect output (74), \dots};
      \node[std] (st) at (5.7,-1.7) {\textbf{Lifecycle Origin:}
        (where; 8 stages, 25 substages)\\[1pt] execution (107), tool
      invocation (101), initialization (44), \dots};
      \draw[ar] (b.east) -- (rc.west);
      \draw[ar] (b.east) -- (mf.west);
      \draw[ar] (b.east) -- (st.west);
  \end{tikzpicture}}
  \vspace{-0.5em}
  \caption{The anatomy of an agent-specific bug along three
    dimensions: root cause (why), manifestation (how), and lifecycle
    origin (where). Each dimension shows its largest categories with
  issue counts, collapsed from a finer set of labels.}
  \vspace{-1.75em}
  \label{fig:taxonomy}
\end{figure}

In a modern framework such as AutoGen or Semantic Kernel, an agent
runs autonomously.
It decides its execution path at runtime, interleaving model calls
with tool calls and handoffs to other agents~\cite{jetbrains2026}.
This execution forms a lifecycle, from initialization through tool
invocation and execution to multi-agent coordination. A bug can
originate at any stage. Knowing each bug's stage of origin shows
where failures concentrate and where to test.
A lifecycle origin locates where a bug began, and a root cause
explains why, but neither says how it will surface.
Many MAS failures raise no error, or show that something broke but
not where or why. Relating a bug's manifestation to its lifecycle
origin shows which stages raise errors and which fail silently.

In this work, we study the agent-specific defects reported and fixed
across six production frameworks.
Anchoring every bug to its merged fix lets us locate where it
originated, not only where it surfaced, and build an anatomy along
three dimensions:
\myNum{i}~its \emph{root cause} (why it occurred), \myNum{ii}~its
\emph{manifestation} (how it surfaced), and \myNum{iii}~its
\emph{lifecycle origin} (where in the agent's execution it originated).
Table~\ref{tab:examples} illustrates these dimensions, and
Fig.~\ref{fig:taxonomy} shows the resulting taxonomy.
The three dimensions map to four research questions, one for each
dimension and a fourth relating them:

\begin{itemize}
  \item \textbf{RQ1 (Root Cause).} Why does a bug occur?
  \item \textbf{RQ2 (Manifestation).} How does it manifest?
  \item \textbf{RQ3 (Lifecycle Origin).} Where in the agent's
    execution does it arise?
  \item \textbf{RQ4 (Relationships).} How do the three dimensions
    relate?
\end{itemize}

We answer them on 303 maintainer-labeled agent issues with merged
fixes from six widely used frameworks, each labeled independently by
two annotators (Cohen's kappa 0.73--0.83 across the three
dimensions).

The largest group of root causes is control- and data-logic faults in
the orchestration code, present in nearly every framework. A second
class is native to multi-agent execution: faulty handoff and lost
shared context, where work or state is dropped between agents.
\textbf{Most defects arise as the agent turns its plan into tool
calls and executes the workflow.}
The tool-invocation and execution stages account for the majority of
issues in every framework (55--79\%), and bugs most often originate
at argument construction, where the framework converts the model's
free-form output into a structured, typed tool call.

\textbf{Where a defect originates is also associated with how it manifests.}
A defect in building a tool call raises an explicit error, whereas a
defect in the agent's output pipeline fails silently: the result is
never emitted, so downstream steps act on a wrong or missing value.
A permutation test confirms the association (Cram\'er's $V = 0.32$),
and lifecycle origin is weakly associated with framework
($V = 0.20$).

\textbf{Silent failures, alongside wrong and incomplete outputs, make
detection a key reliability challenge.}
Our findings point reliability efforts at two places: tests at the
model--tool boundary and monitoring on the paths that fail silently.

This paper makes three contributions:

\begin{itemize}
  \item An empirical characterization of agent-specific failures in
    MAS, showing that a defect's lifecycle origin is associated with
    its manifestation. Model--tool-boundary defects raise explicit
    errors, and output-pipeline defects fail silently.
  \item A taxonomy of agent-specific bugs in LLM-based MAS that
    organizes them along root cause, lifecycle origin, and
    manifestation, grounded in merged fixes. The taxonomy localizes a
    coordination class, faulty handoff and lost shared context, to
    specific stages of the agent lifecycle. Mapped against the
    trace-based MAST taxonomy~\cite{cemri2026why}, ten of our 16
    root-cause groups have no counterpart.
  \item A
    dataset\footnote{\url{https://github.com/kriss-u/TaxoMAS}}
    of 303 fixed agent-specific bugs mined from six widely used
    frameworks, each independently labeled by two annotators with
    substantial-to-strong inter-rater agreement (Cohen's kappa 0.73--0.83).
\end{itemize}

\section{Background}

\subsection{AI Agents and Multi-Agent Systems}
An AI agent is software that autonomously perceives its context,
reasons and plans using an LLM, acts by calling tools or updating
state, and reflects on the outcome to adjust later
steps~\cite{jetbrains2026}. A MAS composes several such agents, each
with a role, a set of capabilities, and access to tools, so that they
collaborate, delegate, and specialize to accomplish tasks difficult
for a single model alone~\cite{guo,xi}.

\subsection{Agentic Frameworks}
Agentic frameworks build and run MAS through three core capabilities:
\emph{orchestration} (how agents are
sequenced and allowed to collaborate), \emph{tools} (how agents
interact with external systems such as APIs and databases), and
\emph{memory} (how state is retained and retrieved across
steps)~\cite{jetbrains2026}.

Frameworks differ most in how they orchestrate
agents~\cite{jetbrains2026}. Graph-based designs (e.g.,
  LangGraph~\cite{langgraph}, the OpenAI Agents
SDK~\cite{openaiagents}) fix the control flow as a directed graph,
favoring determinism and easier debugging. Role-based designs (e.g.,
AutoGen~\cite{autogen}, CrewAI~\cite{crewai}) let agents collaborate
as a team of specialists, trading strict control for simplicity.
Chain-based designs (e.g., LangChain~\cite{langchain}) let an agent
decide the next step dynamically, maximizing flexibility at the cost
of predictability. Planner- and tool-centric variants such as
Semantic Kernel~\cite{semantickernel} sit between these. Despite this
diversity, frameworks share the same underlying abstractions, namely
agent definition, inter-agent communication, task decomposition, and
execution control. This shared structure makes a framework-agnostic
taxonomy possible, since a defect in argument construction or context
handoff applies across frameworks even when the APIs differ. Our
data bear this out: where a bug originates depends only weakly on
the framework, and the theme- and stage-level findings hold when any
framework is removed (Section~\ref{sec:results}).

Our six studied frameworks cover these designs. Dify, Mastra, and
Microsoft Agent Framework orchestrate through workflow graphs: Dify is
a low-code platform whose visual workflows chain agent nodes, each
with its own model, tools, and reasoning strategy, Mastra is a
TypeScript framework for agents and deterministic workflows, and Agent
Framework is a .NET and Python SDK for agents and multi-agent
workflows that unifies the earlier AutoGen and Semantic Kernel.
AutoGen is a role-based multi-agent conversation framework, and
Semantic Kernel is a planner- and tool-centric SDK that orchestrates
LLMs through plugins and planners. Gemini CLI is a terminal-based
coding agent in which a central agent decides at runtime when to
delegate to specialized sub-agents~\cite{geminisubagents}.

\subsection{The Agent Lifecycle}
A bug can originate at any point in an agent's execution. Building on
the perceive, reason, act, and reflect loop that underlies agent
behavior~\cite{xi,yao2023react,shinn2023reflexion,jetbrains2026}, we
organize execution into eight
stages (initialization, planning, tool invocation, execution,
  multi-agent coordination, output validation, feedback and recovery,
and termination), each with substages that we detail in
Section~\ref{sec:results}.

\section{Methodology}
\label{sec:methodology}
\begin{figure}[t]
  \centering
  \IfFileExists{figures/process.pdf}{%
  \includegraphics[width=\columnwidth]{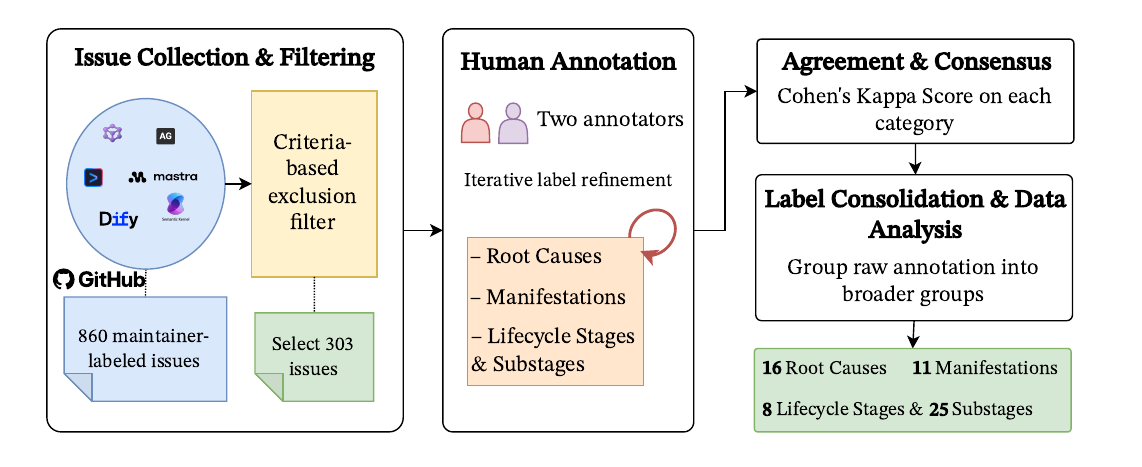}}{%
    \fbox{\parbox[c][3.9cm][c]{0.98\columnwidth}{\centering\footnotesize
        Issue Collection \& Filtering (860 $\rightarrow$ 303) $\rightarrow$
        Human Annotation (two annotators) $\rightarrow$ Agreement \&
  Consensus (Cohen's kappa) $\rightarrow$ Label Consolidation \& Analysis}}}
  \vspace{-1.75em}
  \caption{Overview of the data collection and analysis pipeline.}
  \label{fig:method}
  \vspace{-1.75em}
\end{figure}
Figure~\ref{fig:method} summarizes our pipeline. For RQ1--RQ3, we
report each dimension's distribution and per-framework breakdown,
with lifecycle origin at both stage and substage. For RQ4, we
measure pairwise co-occurrence among the three
dimensions and, since the contingency tables are sparse, test each
association with a permutation test on the chi-square
statistic~\cite{pearson1900}, reporting Cram\'er's
V~\cite{cramer1946} as the effect size.

\subsection{Framework Selection}
We began from the most popular agent frameworks by GitHub stars and
kept those that were actively maintained, with at least one commit in
the prior six months, and that exposed maintainer-assigned agent
labels, on which our collection relies. The six retained frameworks,
Gemini CLI~\cite{geminicli}, Dify~\cite{dify}, Mastra~\cite{mastra},
Microsoft Agent Framework~\cite{agentframework},
AutoGen~\cite{autogen}, and Semantic Kernel~\cite{semantickernel},
span distinct architectures (CLI tools, low-code platforms, and
SDK-style orchestration layers). This diversity keeps the taxonomy
from favoring any single design and led us to define categories
around concerns shared by all six frameworks, such as argument
construction and context handoff. Several widely used frameworks did
not qualify. For example, LangChain~\cite{langchain} maintains no
agent-specific labels and CrewAI~\cite{crewai}'s agent-specific label
has no issues reported under it as of May 2026.
\subsection{Data Collection}
We collected closed GitHub issues from the selected repositories
using the GitHub GraphQL API~\cite{githubapi}. Each repository holds
thousands to tens of thousands of issues, far too many to triage by
hand. The first filter keeps only issues carrying an agent-related
label assigned by maintainers, which grounds the dataset's scope in
each project's own classification. As label vocabularies differ across
projects, we queried each project's own agent-related labels, for
example \texttt{area/agent} for Gemini CLI, \texttt{agents} and
\texttt{multi-agent} for Semantic Kernel, and \texttt{Agents},
\texttt{Tools}, and \texttt{Agent Network} for
Mastra. The second filter keeps only issues that
reference a closing pull request. An
issue without a fix records only the reporter's view of a failure, so
its root cause and origin cannot be confirmed in code, and it may not
be a defect at all. The fix lets annotators examine the repair beside
the issue and keeps the surrounding context stable for replication.
Together, the two filters yield 860 candidate issues for
manual screening.
Table~\ref{tab:dataset} reports the per-repository breakdown.

\begin{table}[t]
  \caption{Dataset composition after filtering.}
  \vspace{-0.5em}
  \label{tab:dataset}
  \centering
  \begin{tabular}{lrrrr}
    \toprule
    \textbf{Framework} & \textbf{Stars} & \textbf{Total} & \textbf{Excluded} & \textbf{Selected} \\
    \midrule
    Gemini CLI~\cite{geminicli}        & 105K & 271 & 204 & 67  \\
    Dify~\cite{dify}                   & 144K & 103 & 74  & 29  \\
    Mastra~\cite{mastra}               & 25K  & 175 & 64  & 111 \\
    Agent Framework~\cite{agentframework} & 11K & 146 & 103 & 43  \\
    AutoGen~\cite{autogenrepo}         & 58K  & 20  & 10  & 10  \\
    Semantic Kernel~\cite{semantickernel} & 28K & 145 & 102 & 43  \\
    \midrule
    \textbf{Total}             &     & \textbf{860} & \textbf{557} & \textbf{303} \\
    \bottomrule
  \end{tabular}
  \vspace{-2em}
\end{table}

\subsection{Filtering Criteria}
A maintainer label marks an issue as agent-related but does not
guarantee it is a genuine defect. Two annotators therefore screened
every candidate independently using the issue description, the linked
PR description, and the diff. We excluded an issue if any of the
following held: \myNum{i}~the issue or PR is a feature request,
refactor, or enhancement; \myNum{ii}~the PR contains multiple
unrelated fixes; \myNum{iii}~the PR contains a fix that does not
match the issue description; \myNum{iv}~the issue is a duplicate of
another; \myNum{v}~the PR was closed without being merged; or
\myNum{vi}~the issue does not concern runtime behavior (e.g.,
build-system or CI bugs, test fixes, or static type-only issues).
Agreement on the keep-or-exclude decision was near-perfect (Cohen's
kappa 0.96). We resolved disagreements before labeling, excluding 557
of the 860 candidates and retaining 303 issues as observations. We call
these bugs \emph{agent-specific}, meaning runtime defects in the agent
functionality that maintainers labeled, whatever their underlying
mechanism.

\subsection{Taxonomy Construction and Labeling}
We built the taxonomy by open coding under a shared guideline,
starting from the bug-cause categories of a prior repository
study~\cite{ray}. We label each bug along the three dimensions, root
cause, manifestation, and lifecycle origin, the last at two levels of
granularity, a coarse stage and a finer substage, with stages that
follow the perceive, reason, act, and reflect loop of an
agent~\cite{xi,yao2023react,shinn2023reflexion,jetbrains2026}. We
deliberately label where a bug
\emph{originates}, not where it \emph{manifests}, because origin
points to the vulnerable component, and we return to the consequences
of this choice in Section~\ref{sec:results}. Origin is a label on
every bug, like root cause and manifestation, so the three can be
related to one another on the same bugs (RQ4). To assign the origin,
annotators read the issue, the PR description, and the diff together
and chose the stage where they judged the fault to have originated,
which can differ from where it surfaced. In AutoGen \#3408, a resumed group chat crashed
with a model API error because the Coder agent's next request held a
tool result without the tool call that produced it. The traceback
points into the chat loop, but the fix changes \texttt{resume}, which
had restored each agent's history without that agent's own messages,
so we labeled the origin as state restoration during initialization.

Both annotators coded the issues independently under the shared
guideline. An issue that fit an existing code and its definition
received that code. If it did not, the annotator either extended the
code's definition to cover the case or, when that was not
appropriate, proposed a new code, while taking care not to dilute
definitions to the point of losing enumerated cases. Whenever an
annotator proposed a new code or definition, the two discussed it,
with the other annotator seeing only the code and its definition, not
the issue that prompted it, and it entered the guideline once both
agreed. Each root-cause code names a mechanism that can
be located and fixed in code, such as
\texttt{missing-propagation-to-internal-agent}, not a symptom.
The first two authors served as annotators for this study. Both had experience in the software industry and in developing agentic applications. Prior to this work, they had also coauthored a large-scale study of MAS~\cite{b1}.

The root-cause and manifestation categories were consolidated from
larger sets of 38 and 19 fine-grained labels to keep the taxonomy
readable without losing the dominant patterns. Each group collects
the fine labels that share the same underlying failure type. For
example, Agent Handoff absorbs several fine labels for distinct ways
context is mishandled at a handoff, such as
\texttt{missing-propagation-to-internal-agent} (Mastra \#14203, a
workspace option never reaching the agents inside it),
\texttt{handoff-missing-required-context} (AutoGen \#3408, a resumed
group chat omitting the agent's own messages), and
\texttt{handoff-context-over-inclusion} (Agent Framework \#3502,
unsupported options forwarded to an agent). Several occur only once,
so we merge them into one group that keeps their shared signal: lost
or mis-scoped context at a handoff. We assess robustness through
cross-framework consistency and by recomputing the findings with the
most-represented frameworks removed (Section~\ref{sec:robust}).

\subsection{Inter-Annotator Agreement and Stability}
Both annotators labeled all 303 issues independently. We computed
Cohen's kappa~\cite{cohen} for the taxonomy labels: 0.76 for root
cause, 0.83 for manifestation, and 0.73 for lifecycle stage, which
is substantial-to-strong agreement. We then
resolved every disagreement through discussion to
produce the final consensus dataset used in all analyses below.

In a subsampling analysis~\cite{hartigan1969} of 30 stratified and 30
random subsets at each fraction from 20\% to 80\%, the mean kappa
stays near the overall
value while its standard deviation falls from about 0.07 to under
0.02.

\section{Results}
\label{sec:results}

\begin{table}[t]
  \caption{Root-cause distribution grouped by theme. The Total column gives the count and its share of all 303 issues. GC: Gemini CLI, DF: Dify, MA: Mastra, AF: Agent Framework, AG: AutoGen, SK: Semantic Kernel.}
  \label{tab:rootcause}
  \vspace{-0.5em}
  \centering
  \footnotesize
  \setlength{\tabcolsep}{3pt}
  \begin{tabular}{lcccccc r}
    \toprule
    \textbf{Root Cause} & \textbf{GC} & \textbf{DF} & \textbf{MA} & \textbf{AF} & \textbf{AG} & \textbf{SK} & \textbf{Total} \\
    \midrule
    \multicolumn{8}{l}{\textit{Coordination and State Management}} \\
    Agent Handoff        &  7 & 2 & 25 & 9 & 5 & 6 & 54 (18\%) \\
    State Management     &  7 & 1 &  5 & 1 & 0 & 4 & 18 (6\%) \\
    Agent Termination    &  0 & 0 &  1 & 1 & 1 & 1 & 4 (1\%)  \\
    Concurrency          &  0 & 0 &  1 & 1 & 0 & 0 & 2 (1\%)  \\
    \textbf{Subtotal}    & \textbf{14} & \textbf{3} & \textbf{32} & \textbf{12} & \textbf{6} & \textbf{11} & \textbf{78 (26\%)} \\
    \addlinespace
    \multicolumn{8}{l}{\textit{Control- and Data-Logic}} \\
    Branch Logic         & 11 & 5 & 14 & 7 & 0 & 9 & 46 (15\%) \\
    Data Transformation  &  5 & 8 & 12 & 5 & 0 & 0 & 30 (10\%) \\
    Data Access          &  5 & 4 &  6 & 4 & 1 & 1 & 21 (7\%) \\
    Execution Order      &  2 & 1 &  6 & 2 & 0 & 4 & 15 (5\%) \\
    \textbf{Subtotal}    & \textbf{23} & \textbf{18} & \textbf{38} & \textbf{18} & \textbf{1} & \textbf{14} & \textbf{112 (37\%)} \\
    \addlinespace
    \multicolumn{8}{l}{\textit{Tool and Interface Contracts}} \\
    Tool Schema          &  6 & 1 &  5 & 2 & 2 & 6 & 22 (7\%) \\
    Output Pipeline      &  2 & 1 &  8 & 6 & 0 & 5 & 22 (7\%) \\
    Output Constraints   &  3 & 0 & 12 & 0 & 1 & 1 & 17 (6\%) \\
    API Call             &  4 & 4 &  4 & 1 & 0 & 2 & 15 (5\%) \\
    \textbf{Subtotal}    & \textbf{15} & \textbf{6} & \textbf{29} & \textbf{9} & \textbf{3} & \textbf{14} & \textbf{76 (25\%)} \\
    \addlinespace
    \multicolumn{8}{l}{\textit{Configuration and Robustness}} \\
    Configuration        &  8 & 1 &  5 & 1 & 0 & 1 & 16 (5\%) \\
    Error Handling       &  0 & 0 &  4 & 2 & 0 & 2 & 8 (3\%)  \\
    Validation           &  3 & 1 &  1 & 1 & 0 & 1 & 7 (2\%)  \\
    Prompt Instruction   &  4 & 0 &  2 & 0 & 0 & 0 & 6 (2\%)  \\
    \textbf{Subtotal}    & \textbf{15} & \textbf{2} & \textbf{12} & \textbf{4} & \textbf{0} & \textbf{4} & \textbf{37 (12\%)} \\
    \midrule
    \textbf{Total}       & \textbf{67} & \textbf{29} & \textbf{111} & \textbf{43} & \textbf{10} & \textbf{43} & \textbf{303} \\
    \bottomrule
  \end{tabular}
  \vspace{-2em}
\end{table}

\subsection{RQ1: Root Causes}
Table~\ref{tab:rootcause} reports the distribution of root causes,
which group into four themes. The largest is control- and data-logic
in the orchestration code: faulty branches, ill-formed data, and
out-of-order steps that misroute execution or pass malformed data to
later steps. It leads or ties in every framework except AutoGen,
whose 10 issues are too few to support category-level claims. A second
theme arises only when several agents share work and covers faulty
handoffs and how work and state pass between agents. The remaining
two concern the contracts between the model and its tools
and the configuration and error handling around them.
Some of these root causes exist only because agents exist, such as a
handoff that drops context. Others are familiar faults, such as a
wrong branch, which we name as such so that existing analyses carry
over. They occur here because the code on the agent's execution path
must handle free-form model and tool output.
We discuss each in turn, starting with coordination.

\stitle{Coordination and State Management (78, 26\%).}
Coordination has little analogue in single-agent systems, and agent
handoff (54, 18\%) is its dominant root cause. A handoff passes the
context the receiving agent needs to continue, and that transfer is
what breaks. Context may never reach the agent, context that should
have stayed behind may travel with it, work may route to the wrong
agent, or the agent may be constructed without the connections it
needs. Agent Framework \#5173 below shows that last case, where
cloning an agent for the handoff drops its function-level middleware,
so the clone loses behavior the original had and the failure
manifests far downstream. In each case the fault is missing,
mis-scoped, or stale state rather than a wrong computed value. Shared
state fails the same way: it is read when invalid, appended without
deduplication, or written to the wrong scope. Concurrency
defects are rare, so these are failures of coordination logic, not
the locks and deadlocks of classic distributed-systems bugs.

\begin{issuebox}{Agent Framework \#5173: Dropped middleware on handoff}
  \py{HandoffAgentExecutor._clone_chat_agent()} passes
  \py{agent.agent_middleware} (agent-level only) instead of
  \py{agent.middleware} (all types) when constructing the cloned
  agent. This silently drops any \py{@function_middleware} registered
  on the original agent, so function-level middleware never executes.

\begin{codediff}
             name=agent.name,
             description=agent.description,
             context_providers=agent.context_providers,
-            middleware=agent.agent_middleware,
+            middleware=agent.middleware,
\end{codediff}
\end{issuebox}

\stitle{Control- and Data-Logic (112, 37\%).}
These faults sit in the orchestration loop, the code that routes
execution and moves data between the model and its tools. Branch
logic (46, 15\%) leads: a wrong operator, variable, or condition, or
a missing branch, misroutes execution. In Dify \#5496 below, a
message-handling conditional omits the tool-result case, so the run
fails on the turn
after a function call, when an unhandled message type reaches the
final \py{else} and raises.
\begin{issuebox}{Dify \#5496: Branch logic}
  An error is raised on the second question after the first function
  call when using a specific model, because a conditional path does
  not handle the post-function-call state.

\begin{codediff}
         elif isinstance(message, SystemPromptMessage):
             message_text = content
+        elif isinstance(message, ToolPromptMessage):
+            message_text = content
         else:
             raise ValueError(f"Got unknown type {message}")
\end{codediff}
\end{issuebox}
The other three differ only in what they corrupt. Data
transformation reshapes a value or drops a needed field, data access
reads an uninitialized value, wrong key, or mistyped field, and
execution order runs a step before its input exists. Their trigger
is agentic: each fires when the code handles free-form model or tool
output, so a branch written for the common case receives an input
the developer did not handle. Mature control-
and data-flow analyses apply to such faults once retargeted from
application code to this orchestration layer.

\stitle{Tool and Interface Contracts (76, 25\%).}
A third group sits at the boundaries between the model, the tools it
calls, and the code that consumes their output, where one component's
output must meet another's expectations. Tool-schema defects (22,
7\%) arise when the tool definition is wrong, incomplete, or missing,
so the framework asks the model to satisfy a contract that does not
match the real function. In AutoGen \#5736 below, the framework
never rebuilds a Pydantic-typed parameter from the JSON the model
emits, so the function gets a raw dict and fails only when it reads
an attribute the dict lacks. The other three sit elsewhere on the
same interface. Output-pipeline defects produce a result but never
emit it, output-constraints defects let unvalidated model
output flow into code that assumes a strict structure, and API-call
defects invoke an external service with the wrong endpoint, method,
parameters, or version. The recurring tension is between a model that
emits loosely structured text and a consumer that expects an exact,
typed contract, which makes this boundary a natural place to check a
call against its schema before it runs.

\begin{issuebox}{AutoGen \#5736: Tool schema}
  A tool parameter annotated with a Pydantic model is not converted
  from raw JSON; the function silently receives a raw dict, not the
  typed object.

  \begin{codediff}
 async def run(self, args: BaseModel, ...) -> Any:
+     kwargs = {}
+     for name in self._signature.parameters.keys():
+         if hasattr(args, name):
+             kwargs[name] = getattr(args, name)
      ...
-             result = await self._func(**args.model_dump(), ...)
+             result = await self._func(**kwargs, ...)
  \end{codediff}
\end{issuebox}

\stitle{Configuration and Robustness (37, 12\%).}
The smallest theme concerns how developers configure agents and guard
them against failure: wrong parameters, missing error handlers,
unchecked inputs, and incomplete prompt instructions. Each is a
missing guard rather than logic that computed the wrong answer, so
defensive checks largely address them, placed in the agent's
configuration and at the boundaries where data enters and leaves.

\begin{findingbox}
  \textbf{Finding (RQ1).} Agent handoff (54, 18\%) is the leading
  root cause and heads a coordination class (78, 26\%) that
  \emph{classical defect taxonomies were not designed to capture}.
  The largest theme, control- and data-logic (112, 37\%), consists of
  familiar faults triggered when orchestration code handles
  free-form model output.
\end{findingbox}

\subsection{RQ2: Manifestations}
Table~\ref{tab:manifest} groups manifestations into four themes by
how visible the failure is. The main split is whether a failure
raises an error. Of the 303 bugs, 172 (57\%) raise none and return a
wrong or missing result that downstream steps accept and act~on.

\stitle{Silent Failures (87, 29\%).}
The operation completes with no error or signal, yet the outcome
diverges from intent, sometimes with side effects such as data loss.
In Mastra \#7319 below, the agent drops the caller's options before
calling the model, so the stream arrives without the requested reasoning and no
error marks the gap.
These failures make the clearest case in our data for built-in
observability.
In a MAS, the gap often opens at a handoff. Agent handoff is the
largest root cause of silent failures (21 of 87), and in Mastra
\#7319 and Agent Framework \#5173 the receiving component never gets
the options or middleware it needs, so it carries on without them and
the failure surfaces far from where it began.

\begin{issuebox}{Mastra \#7319: Silent failure}
  \plain{reasoning-delta} chunks are not emitted in the stream
  output, so downstream consumers receive nothing and no error is raised.
  The caller's \plain{providerOptions}, which request reasoning from the
  model, are dropped when \plain{streamVNext} prepares the model call,
  so the model never produces reasoning. The fix forwards them.

  \begin{codediff}
           maxSteps: result.maxSteps,
+          providerOptions: result.providerOptions,
           options: {
  \end{codediff}
\end{issuebox}

\begin{table}[t]
  \caption{Manifestation distribution grouped by theme. The Total column gives the count and its share of all 303 issues. GC: Gemini CLI, DF: Dify, MA: Mastra, AF: Agent Framework, AG: AutoGen, SK: Semantic Kernel.}
  \label{tab:manifest}
  \vspace{-0.5em}
  \centering
  \footnotesize
  \setlength{\tabcolsep}{3pt}
  \begin{tabular}{lcccccc r}
    \toprule
    \textbf{Manifestation} & \textbf{GC} & \textbf{DF} & \textbf{MA} & \textbf{AF} & \textbf{AG} & \textbf{SK} & \textbf{Total} \\
    \midrule
    \multicolumn{8}{l}{\textit{Silent Failures}} \\
    Silent Failures         & 17 & 10 & 36 & 14 & 0 & 10 & 87 (29\%) \\
    \addlinespace
    \multicolumn{8}{l}{\textit{Incorrect and Incomplete Output}} \\
    Incorrect Output        & 24 &  5 & 27 & 10 & 0 &  8 & 74 (24\%) \\
    Output Completeness     &  3 &  0 &  3 &  2 & 0 &  3 & 11 (4\%) \\
    \textbf{Subtotal}       & \textbf{27} & \textbf{5} & \textbf{30} & \textbf{12} & \textbf{0} & \textbf{11} & \textbf{85 (28\%)} \\
    \addlinespace
    \multicolumn{8}{l}{\textit{Explicit Errors and Tool Failures}} \\
    Unhandled Errors        &  5 & 10 & 32 & 10 & 5 & 15 & 77 (25\%) \\
    Tool Call Errors        &  7 &  3 &  9 &  2 & 3 &  1 & 25 (8\%) \\
    \textbf{Subtotal}       & \textbf{12} & \textbf{13} & \textbf{41} & \textbf{12} & \textbf{8} & \textbf{16} & \textbf{102 (34\%)} \\
    \addlinespace
    \multicolumn{8}{l}{\textit{Liveness and Coordination Breakdowns}} \\
    Execution Loops         &  6 &  0 &  2 &  1 & 0 &  3 & 12 (4\%) \\
    State Corruption        &  3 &  1 &  0 &  2 & 0 &  0 & 6 (2\%)  \\
    System Unresponsiveness &  0 &  0 &  1 &  1 & 0 &  3 & 5 (2\%)  \\
    Context Loss            &  1 &  0 &  1 &  1 & 0 &  0 & 3 (1\%)  \\
    Wrong Agent             &  0 &  0 &  0 &  0 & 2 &  0 & 2 (1\%)  \\
    Premature Termination   &  1 &  0 &  0 &  0 & 0 &  0 & 1 ($<$1\%)  \\
    \textbf{Subtotal}       & \textbf{11} & \textbf{1} & \textbf{4} & \textbf{5} & \textbf{2} & \textbf{6} & \textbf{29 (10\%)} \\
    \midrule
    \textbf{Total}          & \textbf{67} & \textbf{29} & \textbf{111} & \textbf{43} & \textbf{10} & \textbf{43} & \textbf{303} \\
    \bottomrule
  \end{tabular}
  \vspace{-2em}
\end{table}

\stitle{Incorrect and Incomplete Output (85, 28\%).}
A related theme returns a result, just the wrong one, and still
raises no error. The larger case is incorrect output (74, 24\%), a
value that is well-formed but wrong, such as a semantically invalid
structure, a field set to the wrong value, or a run that gives
different results from identical input. Because it is structurally
valid, downstream steps accept it and continue on bad data. Output
completeness is the milder variant, where the agent stops short of
the full result without flagging it or pads valid output with
duplicated content.

\stitle{Explicit Errors and Tool Call Errors (102, 34\%).}
A third theme manifests as observable errors, which at least raise a
signal. Unhandled errors (77, 25\%) are the most frequent, where an
exception escapes uncaught and aborts the run or reaches the user as
a raw stack trace. Tool-call errors (25, 8\%) occur at the interface
between the model and a tool: an invocation fails outright, is
issued with malformed arguments, or returns an error that flows back
into the agent loop. In Mastra \#12654 below, the model treats a
skill's folder name as a callable tool and the call fails with a
tool-not-found error.

\begin{issuebox}{Mastra \#12654: Tool selection}
  Given a \plain{Workspace} that contains skills, the model selects a
  skill's folder name as if it were a callable tool and invokes it
  directly, producing a \plain{Tool {skill_name} not found.} error.
  The fix clarifies in the system instructions that skills are not
  tools and must be activated through the \plain{skill-activate} tool.
  \begin{codediff}
         content:
-          'When a user asks ...',
+          'IMPORTANT: Skills are NOT tools. ...' +
+          'To use a skill, call ...' +
+          'When a user asks ...',
  \end{codediff}
\end{issuebox}

\stitle{Liveness and Coordination Breakdowns (29, 10\%).}
The smallest theme covers failures of progress and coordination
rather than a single wrong value. The agent may enter an
execution loop, repeating an action or re-planning without
converging, or become unresponsive, hanging, deadlocking, or running
far slower than the workload warrants, leaving the run unfinished.
Its internal state can also become inconsistent, so it misbehaves
later even though the immediate step looked fine. The rest are
specific to multi-agent execution: a receiving agent loses context a
prior agent held, a request reaches the wrong handler, or the
orchestrator declares the task complete before it is. In Gemini CLI
\#13113 below, a faulty token estimate counts
encoded binary as text and ends a multi-PDF run early on a false
context-window limit.

\begin{issuebox}{Gemini CLI \#13113: Premature termination}
  Processing a directory of large PDFs in one operation terminates
  early on context-window limits. The token estimate used
  \py{JSON.stringify(request).length}, which counts base64-encoded
  binary parts even though Gemini bills binary data at a fixed token
  cost. The fix sums only the text parts (binary parts are ignored)
  via a helper, \py{estimateTextOnlyLength}.

\begin{codediff}
  const estimatedRequestTokenCount = Math.floor(
-   JSON.stringify(request).length / 4,
+   estimateTextOnlyLength(request) / 4,
  );
\end{codediff}
\end{issuebox}

\begin{findingbox}
  \textbf{Finding (RQ2).} Silent failures (87, 29\%) are the most
  common manifestation, and together with incorrect output (74,
  24\%), over half of the bugs return a wrong or missing result
  without raising an error. \emph{Catching them requires output
  validation.}
\end{findingbox}

\subsection{RQ3: Lifecycle Origin}
Table~\ref{tab:lifecycle} reports where in the agent lifecycle bugs
originate. Defects concentrate in the middle of the lifecycle, where
the agent turns plans into tool calls and executes them. The
tool-invocation and execution stages are the majority origin in
every framework (55--79\% of issues), while the earliest and latest
stages contribute far less. Beyond this
shared majority, the per-framework distributions over stages are
broadly similar (pairwise cosine similarity 0.61 to 0.97, mean 0.83).
Lifecycle origin is weakly associated with framework
(Cram\'er's $V = 0.20$).

\stitle{Initialization and Planning.}
The earlier stages already account for a substantial share of
defects, and initialization (44, 15\%) is the largest stage outside
the two dominant ones. It covers setup before an agent does work,
whether the agent starts fresh or resumes a saved session. Wrong
configuration values or startup parameters, and missing assets such
as prompt templates and tool definitions, leave agents misconfigured
before they execute a step, while state restoration reloads a session
or checkpoint incorrectly, leaving a resumed agent to continue from a
corrupted state. Planning failures (13, 4\%) then send work to the
wrong place, most often by routing it to a sub-agent with the wrong
role or toolset.

\begin{table}[t]
  \caption{Lifecycle origin grouped by stage. Bold rows give per-stage subtotals with their share of all 303 issues. GC: Gemini CLI, DF: Dify, MA: Mastra, AF: Agent Framework, AG: AutoGen, SK: Semantic Kernel.}
  \label{tab:lifecycle}
  \vspace{-0.5em}
  \centering
  \footnotesize
  \setlength{\tabcolsep}{3pt}
  \renewcommand{\arraystretch}{0.95}
  \begin{tabular}{lcccccc r}
    \toprule
    \textbf{Stage / Substage} & \textbf{GC} & \textbf{DF} & \textbf{MA} & \textbf{AF} & \textbf{AG} & \textbf{SK} & \textbf{Total} \\
    \midrule
    \textbf{Initialization}     & \textbf{16} & \textbf{4} & \textbf{6} & \textbf{11} & \textbf{1} & \textbf{6} & \textbf{44 (15\%)} \\
    \quad Config or Params      &  5 & 2 & 2 & 7 & 0 & 4 & 20 \\
    \quad Resource Loading      & 10 & 2 & 3 & 3 & 0 & 1 & 19 \\
    \quad State Restoration     &  1 & 0 & 1 & 1 & 1 & 1 & 5  \\
    \addlinespace
    \textbf{Planning}           & \textbf{5} & \textbf{1} & \textbf{5} & \textbf{0} & \textbf{1} & \textbf{1} & \textbf{13 (4\%)} \\
    \quad Agent Routing         & 2 & 0 & 2 & 0 & 1 & 1 & 6 \\
    \quad Input Validation      & 1 & 1 & 2 & 0 & 0 & 0 & 4 \\
    \quad Goal Interpretation   & 1 & 0 & 1 & 0 & 0 & 0 & 2 \\
    \quad Model Selection       & 1 & 0 & 0 & 0 & 0 & 0 & 1 \\
    \addlinespace
    \textbf{Tool Invocation}    & \textbf{23} & \textbf{17} & \textbf{36} & \textbf{9} & \textbf{5} & \textbf{11} & \textbf{101 (33\%)} \\
    \quad Argument Construction & 11 & 12 & 25 & 5 & 3 & 4 & 60 \\
    \quad Result Parsing        &  7 &  4 & 10 & 2 & 2 & 6 & 31 \\
    \quad Tool Discovery        &  3 &  1 &  1 & 2 & 0 & 1 & 8  \\
    \quad Authorization         &  2 &  0 &  0 & 0 & 0 & 0 & 2  \\
    \addlinespace
    \textbf{Execution}          & \textbf{14} & \textbf{6} & \textbf{47} & \textbf{18} & \textbf{1} & \textbf{21} & \textbf{107 (35\%)} \\
    \quad Orchestration Error      & 9 & 1 & 10 & 6 & 0 & 10 & 36 \\
    \quad Streaming Failure        & 1 & 0 & 14 & 8 & 0 &  9 & 32 \\
    \quad Response Postprocessing  & 3 & 3 & 15 & 0 & 1 &  0 & 22 \\
    \quad Output Integrity         & 1 & 2 &  5 & 4 & 0 &  2 & 14 \\
    \quad Async Timing Error       & 0 & 0 &  2 & 0 & 0 &  0 & 2  \\
    \quad Concurrency Error        & 0 & 0 &  1 & 0 & 0 &  0 & 1  \\
    \addlinespace
    \textbf{Multi-Agent Coord.} & \textbf{5} & \textbf{1} & \textbf{13} & \textbf{4} & \textbf{1} & \textbf{3} & \textbf{27 (9\%)} \\
    \quad Shared Context        & 2 & 1 & 10 & 2 & 0 & 0 & 15 \\
    \quad Handoff Policy        & 1 & 0 &  2 & 1 & 0 & 3 & 7  \\
    \quad Agent Graph Assembly  & 2 & 0 &  1 & 1 & 1 & 0 & 5  \\
    \addlinespace
    \textbf{Output Validation}  & \textbf{0} & \textbf{0} & \textbf{1} & \textbf{1} & \textbf{0} & \textbf{0} & \textbf{2 (1\%)} \\
    \quad Data Fidelity         & 0 & 0 & 1 & 1 & 0 & 0 & 2 \\
    \addlinespace
    \textbf{Feedback \& Recovery} & \textbf{3} & \textbf{0} & \textbf{2} & \textbf{0} & \textbf{0} & \textbf{1} & \textbf{6 (2\%)} \\
    \quad Retry Failure         & 2 & 0 & 2 & 0 & 0 & 1 & 5 \\
    \quad Failure Recovery      & 1 & 0 & 0 & 0 & 0 & 0 & 1 \\
    \addlinespace
    \textbf{Termination}        & \textbf{1} & \textbf{0} & \textbf{1} & \textbf{0} & \textbf{1} & \textbf{0} & \textbf{3 (1\%)} \\
    \quad Stop Condition        & 1 & 0 & 1 & 0 & 0 & 0 & 2 \\
    \quad Handoff on Exit       & 0 & 0 & 0 & 0 & 1 & 0 & 1 \\
    \midrule
    \textbf{Total}              & \textbf{67} & \textbf{29} & \textbf{111} & \textbf{43} & \textbf{10} & \textbf{43} & \textbf{303} \\
    \bottomrule
  \end{tabular}
  \vspace{-2em}
\end{table}

\stitle{Tool Invocation (101, 33\%).}
Tool invocation is where the model's free-form output must become a
precise, typed call. Argument construction has the most repaired issues
of any substage (60, 20\%). Either the model emits arguments that
violate the schema, or
the framework mishandles the call context even when the model is
correct. In Mastra \#13088 below, a workflow step builds a tool call
but never forwards the request context, so the tool runs with an
empty one.

Result parsing is the reverse problem, where the framework fails to
reformat the tool's output, or an exception it raises, into what the
next step expects, and a correct execution still disrupts the agent.

\begin{issuebox}{Mastra \#13088: Dropped request context}
  \py{createToolCallStep} receives the workflow's \py{requestContext}
  but leaves it out of the options passed to \py{tool.execute}, so
  tools fall back to an empty context and lose values such as an
  authenticated API client. The fix forwards it.

\begin{codediff}
    tracingContext: ...,
    workspace: _internal?.stepWorkspace,
+   requestContext,
    suspend: async (...) => {
\end{codediff}
\end{issuebox}

\begin{figure*}[t]
  \centering
  \includegraphics[width=\textwidth]{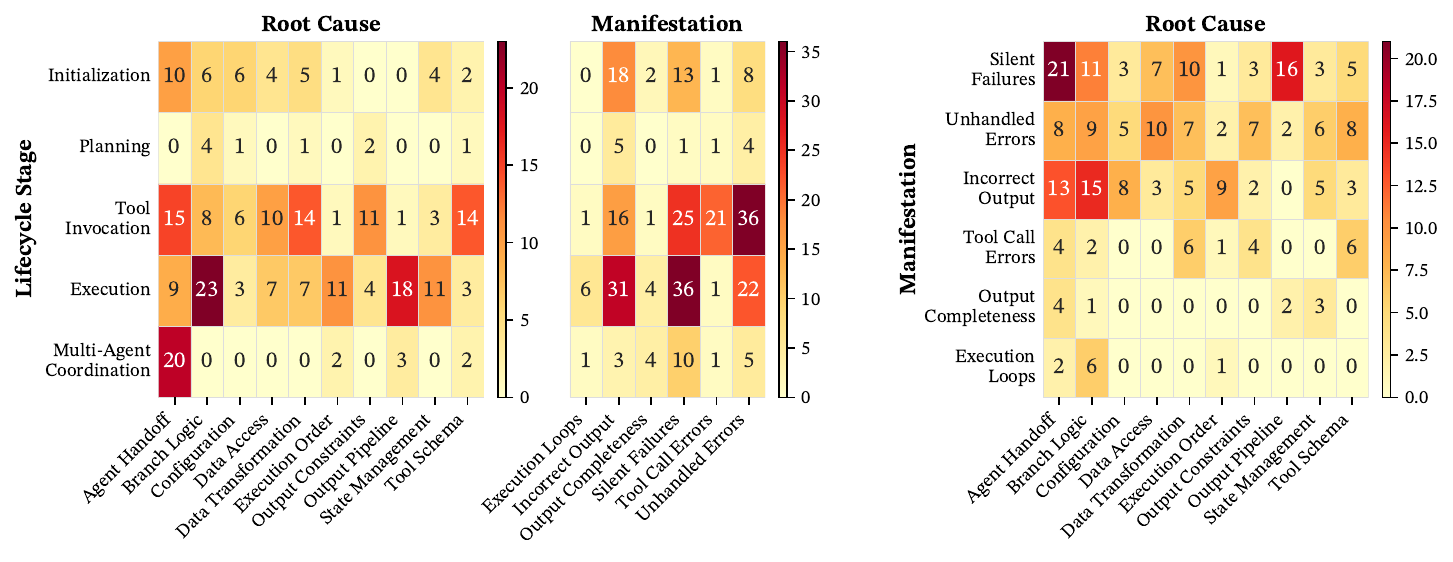}
  \vspace{-2em}
  \caption{Co-occurrence of the three dimensions: lifecycle stage by
    root cause (left), stage by manifestation (middle), and
    manifestation by root cause (right). Cells are issue counts. The
    panels show the 5 most frequent stages, 10 root causes, and 6
    manifestations, and each panel has its own color scale. Origin
    tracks manifestation: tool-invocation defects raise explicit errors
    more than any other stage, while execution defects most often yield
  silent or incorrect output.}
  \vspace{-1.5em}
  \label{fig:cooccurrence}
\end{figure*}

\stitle{Execution and Orchestration.}
Execution (107, 35\%) is the largest stage overall and the most
heterogeneous. Orchestration errors (36, 12\%) lead overall. In
chained or nested workflows, a step runs out of order, is skipped, or
hands off unexpectedly, leaving a later step to depend on a result
that does not yet exist. In Semantic Kernel \#11999, a callback emits
streamed tool output before the call and the result it belongs~to.
\begin{issuebox}{Semantic Kernel \#11999: Execution order}
  An agent with a message callback returns messages out of order: the
  streamed tool output is appended before the function call and its
  result; a later step consumes output that has not yet appeared
  in the expected sequence. The fix appends the call and result
  first, then streams tool output.

\begin{codediff}
+ for content in (call_streaming_content,
+                 result_streaming_content):
+     if content:
+         output_messages.append(content)
  async for sub_content in stream_tool_outputs(...):
\end{codediff}
\end{issuebox}
Streaming failures are a close second. Because agents emit partial
responses as streams, a mishandled chunk, an interruption, or logic
firing at the wrong point can truncate or corrupt the output, often
with no error. Explicit concurrency
and async-timing defects are rare, as the damage in our data happens
earlier, at the tool and orchestration boundaries.

\begin{issuebox}{Agent Framework \#3849: Lost chat history (shared context)}
  In the streaming path, \py{RunStreamingAsync} builds the messages
  sent to the chat client from \py{inputMessagesForProviders}, which
  omits the accumulated chat history. The agent therefore runs
  without the shared context it had built up; the fix sends the full
  message list (\py{inputMessagesForChatClient}) instead.

  \begin{codediff}
- ... = chatClient.GetStreamingResponseAsync(
-     inputMessagesForProviders, chatOptions, ...)
+ ... = chatClient.GetStreamingResponseAsync(
+     inputMessagesForChatClient, chatOptions, ...)
  \end{codediff}
\end{issuebox}
\stitle{Coordination and Closing Stages.}
Multi-agent coordination (27, 9\%) is the one stage that exists
only when agents interact. Shared context (15, 5\%) leads it, with
missing or mis-scoped state passed between agents, as in Agent
Framework \#3849 above.
Handoff-policy defects encode wrong rules for when and to whom
control passes, engaging the wrong agent or firing a handoff under
the wrong condition. Agent-graph-assembly defects wire the
multi-agent topology incorrectly, connecting or ordering agents in a
way the workflow did not intend. The closing stages, output
validation, feedback and recovery, and termination, contribute few defects.

\begin{findingbox}
  \textbf{Finding (RQ3).} Tool invocation and execution are the
  majority origin in every framework (55--79\% of issues). Argument
  construction (60 issues), where free-form model output becomes a
  structured tool call, is the largest substage, making \emph{the
  model--tool boundary the natural place to concentrate testing}.
\end{findingbox}

\subsection{RQ4: Relating Root Cause, Origin, and Manifestation}
We ask whether a bug's root cause, origin, and manifestation are
related or independent. We test the three pairwise relationships,
shown as heatmaps in Figure~\ref{fig:cooccurrence} (stage by root
cause, stage by manifestation, manifestation by root cause). Because
many cells of these tables have low expected counts, we assess each
pair with a permutation test on the chi-square statistic (10{,}000
resamples). All three show a moderate, significant association:
stage and root cause (Cram\'er's $V = 0.36$, $\chi^2 = 267.7$,
$p < 0.001$), stage and manifestation ($V = 0.32$, $\chi^2 = 211.9$,
$p = 0.003$), and root cause and manifestation ($V = 0.30$,
$\chi^2 = 271.9$, $p = 0.004$). The stage--manifestation association
persists when tool-call errors, which by definition arise at tool
invocation, are excluded. The three dimensions are therefore
not independent.

\stitle{Each stage has a characteristic root-cause profile.}
In the left panel, multi-agent coordination is overwhelmingly agent
handoff (20 of 27), execution centers on branch logic and output
pipeline, and tool invocation draws on a broad mix, since a call can
be malformed at the boundary in many ways. Agent handoff describes a
faulty transfer of work or context. Of the 54 handoff defects, 20 had
multi-agent coordination as their lifecycle origin.

\stitle{Where a bug originates is associated with how it manifests.}
In the middle panel, defects that originate at tool invocation manifest
as explicit errors more than at any other stage, even setting aside tool-call
errors, which by definition arise here. Defects that originate in
execution more often reach the output as a wrong or missing result.
These two cells are the largest deviations from independence in the
panel.

\stitle{Some root causes fail silently, others raise errors.}
The right panel relates root cause to manifestation directly. The two
largest groups of silent failures are agent handoff (21) and output
pipeline (16), but they differ in how consistent they are.
Output-pipeline defects fail silently in roughly three-quarters of
cases (16 of 22), between 60\% and 75\% in each framework with more
than two cases. The
mechanism is the same each time: the agent produces a result
internally but never emits it. Agent handoff's silence is larger in raw count
but concentrated in the most-represented framework, so we treat it as
suggestive. At the visible end, data-access defects mostly raise
unhandled errors (10 of 21), and branch logic and execution order
most often yield incorrect output (15 and 9).

\begin{findingbox}
  \textbf{Finding (RQ4).} \emph{How a bug manifests is associated
  with where it originates} (Cram\'er's $V = 0.32$, $p < 0.01$).
  Defects at the model--tool boundary mostly raise explicit errors,
  while output-pipeline defects fail silently in 16 of 22 cases.
\end{findingbox}

\subsection{Sensitivity Analysis}
\label{sec:robust}
We test whether any single framework drives the findings by removing
each of the six in turn (Table~\ref{tab:robust}). Across all six
runs, tool invocation and execution remain the majority origin, the
stage--manifestation association stays moderate, and argument
construction remains the largest substage. Each run still pools the
remaining frameworks, so the within-framework association remains open.

Only two leads change, each under a single removal. The top root
cause becomes branch logic without Mastra, and the top manifestation
becomes unhandled errors without Gemini CLI, so we report each pair as
co-leading. Removing both frameworks together leaves 125 issues, where
agent handoff still edges branch logic (22 vs. 21) and the
association strengthens ($V = 0.43$).

\begin{table}[t]
  \caption{Leave-one-out robustness, dropping one framework per column. Mid-stage origin is the tool-invocation and execution share. AH agent handoff, BL branch logic, SF silent failures, UE unhandled errors.}
  \label{tab:robust}
  \vspace{-0.5em}
  \centering
  \footnotesize
  \setlength{\tabcolsep}{3pt}
  \begin{tabular}{lccccccc}
    \toprule
    & \textbf{Full} & \textbf{$-$AG} & \textbf{$-$DF} & \textbf{$-$SK} & \textbf{$-$AF} & \textbf{$-$GC} & \textbf{$-$MA} \\
    \midrule
    Issues ($n$)             & 303 & 293 & 274 & 260 & 260 & 236 & 192 \\
    Top root cause           & AH  & AH  & AH  & AH  & AH  & AH  & BL  \\
    Top manifestation        & SF  & SF  & SF  & SF  & SF  & UE  & SF  \\
    Mid-stage origin (\%)    & 69  & 69  & 68  & 68  & 70  & 72  & 65  \\
    Stage$\times$manif.\ $V$ & 0.32 & 0.27 & 0.33 & 0.33 & 0.33 & 0.34 & 0.36 \\
    \bottomrule
  \end{tabular}
  \vspace{-2em}
\end{table}

\section{Discussion}

We draw four implications from our findings.

\stitle{Framework-level reliability is largely an orchestration
problem.} Within our scope, which excludes the model's own
reasoning, the largest root-cause group is control- and data-logic in
the orchestration code (RQ1), and it fires when the model's free-form
output meets code written for a fixed contract. A practical step is
to \emph{retarget
mature control- and data-flow analyses to this orchestration layer},
where most defects appear.

\stitle{Silent failures are a key reliability challenge.} Of our 303
bugs, 172 (57\%) raise no error at all: 87 fail silently, and 85
return a wrong or incomplete result that propagates downstream
unchecked (RQ2). Reliability here depends less on handling reported
errors than on \emph{observability
that makes divergence between intended and actual behavior visible}.

\stitle{The model--tool boundary joins free-form output to a strict
contract.} Argument construction (60 bugs), the largest substage of
origin, fails either because the model emits arguments that violate
the schema or because the framework mishandles the call context. The
boundary is therefore a natural place for \emph{contract checks that
validate a call against the tool schema before it executes}.
The Mastra \#13088 repair also suggests testing whether the caller's
request context reaches the tool.

\stitle{Coordination is a first-class agentic concern.} Agent handoff
and shared context have little analogue in single-agent systems,
where the failure is not a wrong value but state that is missing,
mis-scoped, or never propagated between agents. Handoff leads the
root causes only with Mastra included, but coordination stays a
distinct class under every leave-one-out, arguing for
\emph{first-class primitives for context propagation and handoff}.
MAST~\cite{cemri2026why} likewise places coordination among the
major axes of failure.

\section{Threats to Validity}

\stitle{Internal.} Labeling is subjective. We mitigated this with a
shared guideline, substantial-to-strong Cohen's kappa, full
disagreement resolution, and a stratified subsampling stability check.
Because the codes were built on the same issues they label, the
taxonomy could fit this dataset more closely than others. Each new code was
agreed with the annotator who did not propose it, who saw only its
definition, not the issue behind it. The labels the two
annotators assigned to each issue agreed with a kappa of 0.73 to 0.83
across root cause, manifestation, and stage. Assigning the
\emph{origin} stage is an annotator judgment that draws
on the issue, the PR, and the diff. It is hardest when a fix spans
several components or guards against a fault introduced earlier,
since the repaired code and the origin can differ. Stage agreement
(kappa 0.73) measures consistency in applying the coding guideline.

\stitle{External.} Two filters shape our sample. Requiring a merged
fix favors bugs that developers could diagnose and repair, so faults
that are hard to localize, or that were worked around without a fix,
are likely underrepresented. Our distributions describe repaired
defects. We accept this cost because a merged fix provides code-level
evidence for judging each bug's root cause and lifecycle origin.
Requiring maintainer labels ties the sample
to each project's triage practice, which excluded frameworks without
agent labels, such as LangChain, and may miss unlabeled agent bugs,
so our counts are a lower bound. Differences in labeling practice
could shift each framework's mix, but the theme- and stage-level
findings hold under every leave-one-out (Section~\ref{sec:robust}).
Our six open-source frameworks
span CLI, low-code, and SDK designs but may not represent proprietary
systems.

\stitle{Construct.} Rare categories such as termination reflect
origin attribution, not manifestation rarity. Because defects in the
model's own reasoning are out of scope, our root causes describe the
framework code around the model, not evidence that model reasoning
never fails.

\stitle{Reliability.} Every issue is paired with its merged fix, so the
evidence behind each label stays public and fixed in time. Our
replication package releases the 303 labeled issues with their links,
both annotators' independent labels, the annotation guideline with
the definition of every code, and the scripts that compute our
statistics and figures.

\section{Related Work}

\subsection{Mining Software Repositories and Defect Taxonomies}
Repository mining has long characterized how software is built and
maintained at scale, including code-quality trends~\cite{ray}, defect
prediction~\cite{kim,rahman}, the evolution of machine-learning
artifacts~\cite{castano}, and the bug characteristics of quantum
software~\cite{qsw}. Defect
taxonomies in this tradition, such as orthogonal defect
classification~\cite{odc}, target conventional software. We apply
this tradition to MAS bugs, a defect class such taxonomies were not
designed to express.

\subsection{Multi-Agent Systems and Their Reliability}
\begin{table}[t]
  \caption{Mapping MAST's failure modes to our categories (R root cause, M manifestation). $=$ same concept, $\subset$ ours names the code mechanism behind the mode, -- no counterpart.}
  \label{tab:mast}
  \vspace{-0.5em}
  \centering
  \footnotesize
  \setlength{\tabcolsep}{3pt}
  \begin{tabular}{@{}p{0.40\columnwidth}p{0.50\columnwidth}c@{}}
    \toprule
    \textbf{MAST mode} & \textbf{Our counterpart} & \\
    \midrule
    \multicolumn{3}{@{}l}{\emph{System design issues}} \\
    1.1 Disobey task specification      & R: Prompt Instruction                          & $=$ \\
    1.2 Disobey role specification      & M: Wrong Agent                                 & $=$ \\
    1.3 Step repetition                 & M: Execution Loops                             & $=$ \\
    1.4 Loss of conversation history    & M: Context Loss; R: Agent Handoff, State Management & $\subset$ \\
    1.5 Unaware of termination conditions & R: Agent Termination                         & $=$ \\
    \addlinespace
    \multicolumn{3}{@{}l}{\emph{Inter-agent misalignment}} \\
    2.1 Conversation reset              & R: State Management                            & $\subset$ \\
    2.2 Fail to ask for clarification   & --                                             & -- \\
    2.3 Task derailment                 & --                                             & -- \\
    2.4 Information withholding         & R: Agent Handoff                               & $\subset$ \\
    2.5 Ignored other agent's input     & --                                             & -- \\
    2.6 Reasoning-action mismatch       & --                                             & -- \\
    \addlinespace
    \multicolumn{3}{@{}l}{\emph{Task verification}} \\
    3.1 Premature termination           & M: Premature Termination & $=$ \\
    3.2 No or incomplete verification   & R: Validation, Output Constraints; M: Silent Failures, Incorrect Output, Output Completeness & $\subset$ \\
    3.3 Incorrect verification          & R: Validation                                  & $\subset$ \\
    \midrule
    \multicolumn{3}{@{}p{0.95\columnwidth}@{}}{\emph{Ours only.} R: Branch Logic, Data Transformation, Data Access, Execution Order, Tool Schema, Output Pipeline, API Call, Configuration, Error Handling, Concurrency. M: Unhandled Errors, Tool Call Errors, State Corruption, System Unresponsiveness. Lifecycle origin (8 stages).} \\
    \bottomrule
  \end{tabular}
  \vspace{-1em}
\end{table}

Multi-agent systems predate LLMs, with established work on agent
communication, coordination, and fault tolerance in rule-based
agents~\cite{wooldridge2009,klein2003}, whose deterministic failure
modes differ from the LLM-driven coordination we study. Research on
LLM-based MAS has largely targeted capability, such as architectures,
coordination, reasoning, tool use, and
benchmarking~\cite{guo, xi, wang2024survey, yao2023react,
  shinn2023reflexion, hong2024metagpt,
  qin2024toolllm, patil2024gorilla, agentbench, park,
jimenez2024swebench, hou2024llm4se},
with little attention to how the surrounding engineering breaks. The
closest reliability effort, MAST~\cite{cemri2026why}, groups the
failures in 1,642 execution traces of seven MAS, such as ChatDev and
MetaGPT, running benchmark tasks into 14 modes. Its systems overlap
with our six frameworks only
through AG2, a fork of AutoGen, and its unit is a failed task run,
not a fixed defect, so its labels cannot be mapped onto ours issue by
issue. We therefore compare the taxonomies by their definitions
(Table~\ref{tab:mast}), a mapping that reflects our reading of MAST's
modes. Two of our 16 root-cause groups, prompt instruction and agent
termination, match a MAST mode. Four, led by agent handoff, name the
code mechanism behind one, as when a handoff that never propagates
context appears in a trace as information withholding. The other ten,
from branch logic to tool schema, have no counterpart, and neither do
manifestations such as unhandled errors, tool-call errors, and
unresponsive systems, because MAST \emph{describes how agents behave, not
how framework code fails}. Where a MAST mode does apply, it merges what
our dimensions separate. The nine bugs that manifest as runaway
repetition, which fall under step repetition or unawareness of
termination conditions, stem from five root causes at three lifecycle
stages. Conversely, four MAST modes, such as task derailment, concern
model reasoning, which our scope excludes. Both views place
coordination among the main axes of failure,
and ours adds the code-level root cause and lifecycle origin that a
trace cannot reveal. LLM-reliability work likewise focuses on model-level
behavior such as hallucination~\cite{ji2023hallucination}, not the
layer where model output meets orchestration code.

\subsection{Empirical Studies of MAS Issues}
A large-scale study across eight MAS frameworks quantified issue
categories and found bugs and coordination challenges to be a
substantial share~\cite{b1}, using automated classification such as
topic modeling~\cite{grootendorst}. It treated bugs as a single count,
leaving open why they occur and where they originate. Closer in aim,
Xue et al.~\cite{xue2025} classify
agent-framework bugs by root cause, symptom, and architectural
component, and relate root cause to symptom. Zhang et
al.~\cite{zhang2026agentic} study 409 fixed bugs in five agentic
frameworks, sharing only AutoGen with ours, relate symptom, root
cause, and a five-layer architecture, and identify the conditions
that trigger each bug. Their sample covers all bug-labeled issues, so
dependency, documentation, and user-misuse faults appear among their
root causes, and agent-specific faults make up 22\%. We keep only
maintainer-labeled agent issues with runtime defects. Both studies
place a bug in an architectural component or layer, such as agent
construction or orchestration, not at the point in execution where
the bug arises. We add that point as a lifecycle origin and relate it
to how each bug manifests, in multi-agent frameworks where handoff
between agents emerges as its own class of root cause. Crashes and
errors are 54\% of the symptoms of Zhang et al., who note that their
data exclude silent failures, whereas 57\% of our bugs raise no error.
Zhu et al.~\cite{zhu2026bugs} assign 998 issue reports from CrewAI
and LangGraph to five agent lifecycle stages and report root causes
and symptoms per stage, led by API misuse, API incompatibility, and
documentation desync. They label from the issue text alone, open
issues included. We locate each bug's origin from its merged fix, at
eight stages and 25 substages, and test how origin relates to
manifestation.

\subsection{Fault Taxonomies for AI and ML Systems}
Our method follows work building grounded fault taxonomies for AI
systems, from deep-learning bug
studies~\cite{humbatova,islam,zhangtf,thung} to bugs inside DL
libraries and frameworks~\cite{jia2021tfbugs,chen2023dlbugs}. These
share our premise that AI systems fail in ways classical taxonomies
do not anticipate, but differ in subject, as their faults stem from
model definition and training (e.g., unbalanced data, wrong layer
configuration), whereas ours arise from the orchestration,
tool-invocation, and coordination logic around an already-trained
model. Islam et al.~\cite{islam} also ask which stages of a
deep-learning pipeline are most bug-prone. We make the analogous
location in agent execution a full dimension of the taxonomy,
alongside root cause and manifestation, and test how it relates to
the way a bug manifests (RQ4).

\section{Conclusion}
\label{sec:conclusion}

We studied 303 fixed agent-specific bugs across six widely used
LLM-based multi-agent frameworks. Lifecycle origin is associated with
manifestation. Defects at the model--tool boundary often raise explicit
errors, while output-pipeline defects often fail silently. Faulty handoff
and lost shared context between agents form a class with no analogue
in single-agent code. We release the dataset to support MAS reliability
research.

\section*{Acknowledgment}
This material is based upon the work supported in part by the U.S. National Science Foundation (NSF) under Grant numbers~2616791 and 2616792. Any opinions, findings, and conclusions or recommendations expressed in this material are those of the authors and do not necessarily reflect the views of the NSF.

\IEEEtriggeratref{44}
\bibliographystyle{IEEEtran}
\bibliography{references}

\end{document}